\documentclass[letterpaper]{article}

\usepackage[T1]{fontenc}

\usepackage{geometry}
\usepackage{setspace}

\usepackage{achemso}

\usepackage{graphicx}
\usepackage{float}
\newfloat{scheme}{htbp}{los}
\floatname{scheme}{Scheme}
\floatname{chart}{Chart}
\newfloat{graph}{htbp}{loh}

\usepackage{physics}
\usepackage{amsmath}
\usepackage{subcaption}
\usepackage[percent]{overpic}

\usepackage{authblk}
\author[1]{Kyla~C.~Rutherford}
\author[1]{Hugh T. Sullivan}
\affil[1]{Department of Physics, School of Science, RMIT University, Melbourne, Victoria, Australia}
\author[2]{Harini~Hapuarachchi*}
\affil[2]{School of Electrical and Computer Engineering, University of Sydney, Sydney, Australia}
\author[1]{Jared~H.~Cole}

\title{Electro-absorption in CdSe nanoplatelets}
\date{*Corresponding author email: harini.hapuarachchi@sydney.edu.au (H. Hapuarachchi)\\
Email: kyla.rutherford@rmit.edu.au (K. C. Rutherford), \\jared.cole@rmit.edu.au (J. H. Cole)}

\begin{document}

\maketitle

\begin{abstract}
  This work numerically evaluates the electronic and optical properties of single excitons in CdSe colloidal nanoplatelets exposed to an external electric field.
  Due to their strong one-dimensional confinement and the large dielectric contrast between the semiconductor and its surrounding ligands, the Coulomb interaction between electron-hole pairs is greatly enhanced.
  To this end, nanoplatelet geometries have been suggested as alternative candidates for electro-absorption modulation, with highly tunable electro-optical changes at substantially lower electric field strengths compared to quantum dots. 
  Within the effective mass approximation, we successfully treat of the attractive Coulomb force between electron-hole pairs self-consistently using the Schrödinger-Poisson equations. 
  Using the finite element method, we can reliably calculate the excitonic eigenenergies and corresponding wavefunctions necessary to evaluate optical density changes due to an applied field. 
  We show that the strength of the quantum-confined Stark effect is strongly influenced by the nanoplatelet orientation relative to the applied field and their lateral size. 
  We also demonstrate that field-induced spectral broadening is greatly enhanced in ensembles of nanoplatelets with all three length scales differing, but absent in the electro-absorption of those with uniform dimensionality.
\end{abstract}

\section*{Keywords}

Colloidal semiconductor nanostructures, 
Electro-absorption modulation, 
Schrödinger-Poisson equations

\section*{Abbreviations}

Nanoplatelet (NPl), 
Electro-absorption (EA), 
Quantum Confined Stark Effect (QCSE)

\section{Introduction}\label{sec.intro}

Recent studies suggest that the high aspect ratio of colloidal nanoplatelet (NPl) structures may improve the performance of next-generation electro-absorption (EA) modulators \cite{scott_time-resolved_2016}. 
These semiconductor nanocrystals, typically composed of CdSe, exhibit strong quantum confinement along one dimension, with minimal to no confinement in the remaining two dimensions. 
This level of confinement is achieved by precisely controlling the thickness to just a few atomic monolayers, while the lateral size can extend from ten to one hundred nanometres. 
In contrast to spherical quantum dots, NPls allow greater freedom of charge carriers in the plane (the two lateral dimensions), while maintaining strong confinement along the thickness \cite{li_uniform_2012}.
This provides novel optoelectronic properties consistent with semiconductor nanocrystals, while also generating a variety of other unique, low-dimensional effects. 
Typical signatures of the NPl geometries include extremely narrow and intense emission lines, large absorption cross-sections, and high optical gain \cite{ithurria_colloidal_2011, bouet_flat_2013, pelton_carrier_2018, yu_optical_2020}. 
These characteristics make them highly desirable for a variety of applications, including electro-optical switches, efficient light sources for displays and LEDs, low-threshold lasers, sensors and photocatalysis \cite{sigle_ultrathin_2015,lorenzon_reversed_2015,yu_optical_2020}.

One key phenomenon observed in semiconductor NPl structures is the unusually large exciton binding energy between an electron-hole pairs \cite{shornikova_exciton_2021, yu_optical_2020}. 
In bulk CdSe and CdSe quantum dots, exciton binding energies typically range from a few meV to tens of meV. 
However, for CdSe NPls, these binding energies can reach hundreds of meV. 
This significant increase is attributed to the interplay between strong one-dimensional confinement of the NPls and the large dielectric contrast between the NPls and their surrounding organic ligands. 
For instance, the dielectric constant of oleic acid, a common organic ligand, is 2.1 \cite{Wohlfarth1996}, much smaller than that of typical semiconductor materials. 
As a result, the organic ligand environment applies a large dielectric screening effect on the Coulomb interaction between the negatively charged electron and positively charged hole, leading to a dielectric-enhancement effect on the exciton binding energy
\cite{Movilla2020}.

Similar to quantum dots, the optical absorption of NPls exposed to an external electromagnetic field is altered due to the quantum confined Stark effect (QCSE) \cite{tepliakov_field-induced_2016}. 
Although larger nanostructures promise to exhibit stronger absorption changes, they are at a disadvantage once their dimensions exceed the exciton Bohr radius (typically 3.5-4 nm in CdSe), a condition necessary to mitigate large exciton binding energies. 
NPl structures, however, offer the combination of extended lateral dimensions and strong quantum confinement, making them particularly promising for EA applications.
Achtstein et al. \cite{achtstein_electroabsorption_2014} experimentally confirmed this potential by studying the optical absorption spectra of NPls in an electric field. 
Their findings revealed that strong one-dimensional confinement in NPls leads to giant oscillator strengths and absorption changes up to 10 times larger than those in spherical quantum dots. 
Interestingly, the magnitude of these changes decreased with increasing NPl thickness, a behaviour that contradicts the QCSE observed in conventional quantum wells  \cite{miller_band-edge_1984}. 
This discrepancy is attributed to lateral size inhomogeneities and the associated broadening of the exciton wavefunction \cite{achtstein_electroabsorption_2014,miller_band-edge_1984}.
Theoretical calculations by Tepliakov et al. \cite{tepliakov_quantum_2016, tepliakov_field-induced_2016} confirm that NPls can achieve greater absorption changes than spherical QDs at significantly lower electric fields, simply by varying their lateral dimensions. 
These effects make NPls especially attractive for EA modulation, where control over spectral response is critical.

Most theoretical treatments of NPls under electric fields rely on an analytic two-band effective mass approximation, often excluding the electron-hole Coulomb interaction and incorporating the electric field via perturbation theory \cite{tepliakov_quantum_2016, tepliakov_field-induced_2016}. 
As this is an exciton problem, an accurate representation of the Coulomb interaction term between the electron-hole pair is necessary. 
However, proper handling of this term can be complicated and is often ignored under strong confinement as this term is considered negligible compared to the kinetic energy \cite{klimov_single-exciton_2007, bockelmann_interband_1992}. 
While this simplification offers computational ease and generates reasonable estimates of excitonic energy shifts, it does not capture changes to the wavefunction, which are essential for accurately predicting optical properties such as oscillator strength \cite{sahin_self-consistent_2009}. 
Another critical limitation of the current theoretical treatments lies in the chosen boundary conditions. 
The electron and hole wavefunctions are often set to vanish at the NPl surface, neglecting their tendency to extend into the surrounding media \cite{tepliakov_quantum_2016, tepliakov_field-induced_2016}. 
As a result, the electron-hole pair is artificially isolated to the quantum structure and any interaction with the surrounding environment is omitted. 
This simplification excludes the influence of ligands and the dielectric environment, thereby ignoring any screening of the external electric field and dielectric enhancement effects. 
Given the large exciton binding energies in NPls, properly accounting for the environmental interactions is essential for accurate electro-optical calculations.

We simulate the exciton transition energy of CdSe NPls.
By including proper treatment of the attractive Coulomb force between electron-hole pairs and accounting for the dielectric enhancement effect, we reliably evaluate the exciton transition energy.
We adopt a self-consistent Schrödinger-Poisson method which allows for an accurate account of the Coulomb interaction. 
This model aims to provide a more complete picture of the electronic properties in colloidal CdSe NPls and to accurately predict electro-absorption signatures driven by quantum and dielectric confinement.
While more sophisticated yet highly computationally expensive methods to generate the exciton transition energies and Coulomb potential exist, our aim is to investigate the magnitude of electro-absorption changes for the NPl under an electric field. 
As such, the chosen method is sufficient to generate a clear description of the physical mechanisms involved. 

\section{Numerical model of Nanoplatelet structures}\label{sec.method}

\subsection{Finite element method}\label{sec.FEM}

The structures considered within this study are theoretically represented using the effective mass approximation and numerically simulated using the finite element method (FEM). The resulting exciton eigenenergies and wave functions are then used to generate qualitative QCSE analysis by examining the Stark shift, transition dipole moment and change in optical density upon the introduction of an external electric field. 

The excitons are modeled within the CdSe NPl structures using the self-consistent Schrödinger-Poisson equation, which consists of the electron-hole Coulomb interaction included within the single-particle potentials. We express the single-particle Schrödinger equation used in calculating the electron and hole separately as follows
\begin{equation}\label{Eq.ShroElectron}
    \bigg(-\frac{\hbar^2}{2}\div{\boldsymbol{M}_e(\boldsymbol{r}_e) \grad} +V_e(\boldsymbol{r}_e) + V_F - |q|\phi_h \bigg)\psi_e(\boldsymbol{r}_e) \\
    = E_e\psi_e(\boldsymbol{r}_e)
\end{equation}
for the electron and

\begin{equation}\label{Eq.ShroHole}
    \bigg(-\frac{\hbar^2}{2}\div{\boldsymbol{M}_h(\boldsymbol{r}_h) \grad} +V_h(\boldsymbol{r}_h) + V_F - |q|\phi_e \bigg)\psi_h(\boldsymbol{r}_h)
    = E_h\psi_h(\boldsymbol{r}_h)
\end{equation}
for the hole. 
This calculation obtains the envelop wavefunction for the electron, $\psi_e(\boldsymbol{r}_e)$, and hole, $\psi_h(\boldsymbol{r}_h)$, as well as the electron energy, $E_e$, relative to the conduction band minimum, and hole energy, $E_h$, relative to the valence band maximum.
The first term in each of these equations is the kinetic energy term, including the spatially varying effective mass tensor 
\begin{equation}\label{EMTensor}
	\boldsymbol{M(r)} = \begin{pmatrix}
		1/m_{xx} & 1/m_{xy} & 1/m_{xz}\\
		1/m_{yx} & 1/m_{yy} & 1/m_{yz}\\
		1/m_{zx} & 1/m_{zy} & 1/m_{zz}
	\end{pmatrix}
\end{equation}
with $m=m^*m_0$, where $m^*$ is the effective mass of the particle and $m_0$ is the rest mass of the electron.
The second term defines the finite confining potential experienced by the electron and hole, $V_e(\boldsymbol{r}_e)$ and $V_h(\boldsymbol{r}_h)$ respectively. 
This term accounts for the band offsets at the interface of the CdSe NPl and its surrounding medium. 
In this model, we consider the NPl's to be emersed within an aqueous solution with a ligand dielectric environment. 
The third term includes the effects of any electromagnetic potential. 
For the case of an electric field of strength $F$ applied along the $z$-direction, we include $V_F = \pm q_{e/h}Fz$, where $q_{e/h}$ considers the electronic charge for the electron and hole respectively. 
The fourth and final term on the left side of the equation accounts for the electrostatic Coulomb potential between the electron and the hole. In this regime, the electron is considered to feel a Hartree potential due to the hole, $\phi_h$, while the hole experiences a Hartree potential due to the electron, $\phi_e$. 

The first step of the self-consistent process numerically solves Eqs.~\ref{Eq.ShroElectron} and \ref{Eq.ShroHole} without including the Hartree potential in order to generate the individual electron and hole eigenenergies and wavefunctions. 
The electric potential resulting from the electron and hole can be found with Poisson's equation using the probability density of the corresponding charge carrier. For the case of the electron we have,
\begin{equation}\label{Eq.PoisE}
	\laplacian{\phi_e} = -q_e \frac{\psi_e^*\psi_e}{\epsilon_r\epsilon_0}
\end{equation}
and for the hole,
\begin{equation}\label{Eq.PoisH}
	\laplacian{\phi_h} = -q_h \frac{\psi_h^*\psi_h}{\epsilon_r\epsilon_0}.
\end{equation}
where $\epsilon_r$ is the relative permittivity or the dielectric constant, $\epsilon_0$ is the permittivity of a vacuum,

These potentials are then added to the corresponding single-particle Schrödinger equation, Eqs.~\ref{Eq.ShroElectron} and \ref{Eq.ShroHole}, which are solved once again, generating a new charge distribution. This process forms a self-consistent loop until the individual energies of the electron and hole have converged. Finally, the total energy of the exciton is calculated by
\begin{equation}\label{Eq.exciton}
    E_{exc} = E_g + E_e^0 + E_h^0 - E_{coul}
\end{equation}
which includes the band gap of the semiconductor, $E_g$, the non-interacting electron and hole energies calculated before the self-consistent loop, $E_e^0$ and $E_h^0$ respectively, and the resulting Coulomb energy of the electron-hole pair, $E_{coul}$ which can be determined as follows,

\begin{equation}
    E_{coul} = \frac{\big(E_e^0 - E_e\big) + \big(E_h^0 - E_h\big)}{2}.
\end{equation}
Thus, the total exciton energy is the photon energy required to create an exciton transition.

The absorption spectra of CdSe NPls is dominated by the lowest-energy heavy-hole exciton transition. 
Using the material constants presented in Table~\ref{tab:matParametres}, we successfully calculate exciton transition energies consistent with those observed experimentally \cite{shornikova_exciton_2021}.
\begin{table}
    \caption{The material parameters for a CdSe NPl and its surround environment.}
    \label{tab:matParametres}
    \centering
    \begin{tabular}{ c c c }
        \hline
         &  CdSe& Environment\\
         \hline
         $E_g$ (eV)&  1.75& -\\
         $m_e^*$ &  0.104& 1\\
         $m_{h\parallel}^*$&  0.19& 1\\
         $m_{h\perp}^*$& 0.9&1\\
         $V_e$ (eV)&  0& 10.6\\
         $V_h$ (eV)&  0& 7.7\\
         $\epsilon_r$&  9.3& 2.1\\
         ref. & \cite{benchamekh_tight-binding_2014, shornikova_exciton_2021} & \cite{benchamekh_tight-binding_2014, wohlfarth_refractive_1996} \\
         \hline
    \end{tabular}
\end{table}

It is important to note that the electric field response of NPl structures requires careful treatment to solve numerically. 
This is due to the competing influence of the attractive Coulomb force between an electron-hole pair and an electric field applied parallel to the large lateral dimension of the NPl.
We accelerate the numerical convergence using a linear multi-step style method within our self-consistent schema.
A detailed description of this approach is given in the appendix~\ref{Ap.multstep}.

\subsection{Boundary conditions}\label{sec.boundary}

\begin{figure}
    \centering
    \includegraphics[width=0.7\linewidth]{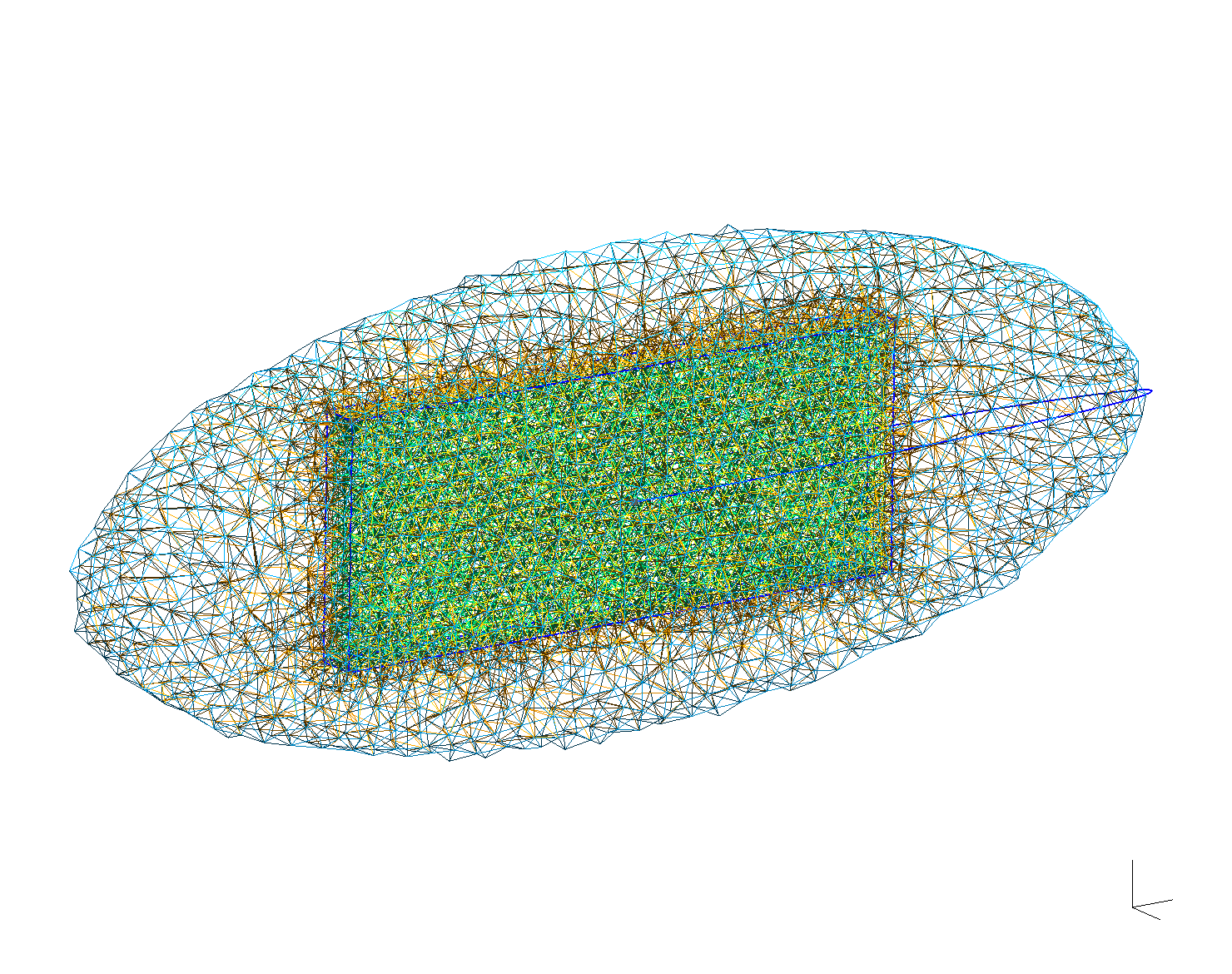}
    \caption{An example nanoplatelet geometry and its surrounding region, generated in \textit{Gmsh} with a coarse tetrahedron mesh. It is important to note that this particular mesh is an example only and was not used for the calculation presented in this text.}
    \label{fig:3dmesh}
\end{figure}

NPl's exhibit unusually large exciton binding energies due to the ligand-induced dielectric enhancement effect. 
For this reason, it is insufficient to limit our numerical calculations strictly to the boundaries of the nanostructure. 
Thus, the modelled FEM mesh extends beyond the boundary of the NPl structure, including the influence of the immersive aqueous environment. 
An example of the total modeled region is depicted in Fig.~\ref{fig:3dmesh}, along with a coarse tetrahedron mesh. 
In order to reduce simulation times, we apply a mesh with varying density throughout the entire modelled region.
For mesh points in and around the location of the nanoplatelet an adequately high mesh density will be required, as this is the region where the exciton resides, and lower densities will reduces the quality of calculations. 
Throughout the remainder of the enclosing region, both the wavefunction and Coulomb potential will effectively approach a constant.
For this reason, the mesh density here will have less of an impact on calculations and can be set much coarser.
Although the mesh density presented in Fig.~\ref{fig:3dmesh} was not used for the calculations presented in this work, it demonstrates the varying mesh density.

At the material-boundary interface we employ a non-alloyed, step-like dielectric constant and confinement potential. 
Due to the large band offset between the NPl structure and the immersive aqueous environment ($V_{e/h}$ in Table~\ref{tab:matParametres}), the electron and hole wavefunctions are predominately confined to the NPl. 
Thus, it is sufficient to apply Dirichlet boundary conditions when solving the Schrödinger equation (Eq.~\ref{Eq.ShroElectron} and \ref{Eq.ShroHole}). Here the solution to the electron and hole wavefunction is defined as zero at the edges of the domain \cite{rapp_engineering_2017}.
However, this is not the case for the Coulomb potential. 
Instead the electric potential generated by the electron and hole is capable of extending beyond the modelled region. 
While solving the Poisson equation (Eq.~\ref{Eq.PoisE} and \ref{Eq.PoisH}), the electric potential $\phi_{e/h}$ generated by the electron or hole can be calculated at the boundary as,
\begin{equation}
	\phi_{e/h}(\boldsymbol{r}) = \frac{1}{4\pi\epsilon_0}\sum_{i=1}^{N} \frac{\Delta\boldsymbol{V}_i'\rho(\boldsymbol{r}_i')}{|\boldsymbol{r} - \boldsymbol{r}_i'|}
\end{equation}
where $\boldsymbol{r}$ is the point at which the potential is evaluated, $\boldsymbol{r}_i'$ is a point within the modelled region with a charge density of $\rho(\boldsymbol{r}_i')$ and volume element of $\Delta\boldsymbol{V}_i'$. The summation is evaluated by collecting a random distribution of points (see Appendix~\ref{Ap.randomSampling}) within the FEM mesh, effectively generating an unbiased set of discrete points to approximately represent the continuous charge distribution throughout the NPl structure and its immediate environment. 

\subsection{Optical density calculations}\label{sec.OD}

We conduct optical density ($OD$) calculations to identify the electric field induced absorption changes for a given electric field strength. Once the eigenenergies and wavefunctions have been computed for the electron-hole pair, the optical density can be evaluated from the optical frequency, $\nu$, for a given interband or excitonic transition as,
\begin{equation}\label{Eq.OpticalDensity}
	OD(\nu)/\nu \sim \big|\bra{f}H_{int}\ket{i}\big|^2 s(\nu)
\end{equation}
where $\bra{f}H_{int}\ket{i}$ is the transition element of the interaction Hamiltonian describing an exciton transition from the initial state $\ket{i}$ in the valence band, to the final state $\ket{f}$ in the conduction band. 

For an interband transition, the matrix element takes the form
\begin{equation}\label{interTrans}
	\bra{f}H_{int}\ket{i} = \bra{u_e}H_{int}\ket{u_h}_{cell} \bra{\psi_e}\ket{\psi_h}.
\end{equation}
consisting of the slowly varying modulation of the envelope wavefunctions, $\psi_e$ and $\psi_h$, and the rapidly oscillating, cell-periodic, Bloch waves, $u_e$ and $u_h$, reflecting the crystalline structure of the material. 
The key quantity in this expression is the overlap integral of the envelope function, $\bra{\psi_e}\ket{\psi_h}$, and tells us which transitions are more likely to occur.

The square of the matrix element returns transition strength for a given transition,
\begin{equation}\label{Eq.MatrixElement}
	\big|\bra{f}H_{int}\ket{i}\big|^2 = \biggl(  \frac{e^2 \hbar^2}{2\mu E_{exc}} \biggr) f_{fi}
\end{equation}
where $E_{exc}$ is the exciton transition energy obtained from Eq.~\ref{Eq.exciton}; $\mu$ is the reduced mass of the electron and hole, and $f_{fi}$ is the unit-less oscillator strength given by,
\begin{equation}
	f_{fi} = \frac{E_p}{2E_{exc}} \big|\bra{\psi_f}\ket{\psi_i}\big|^2.
\end{equation}
For simplicity, we introduce the Kane momentum parameter $E_p$ to approximate the overlap of the Bloch wavefunction, which is $E_p = 17.5$ eV for CdSe \cite{gollner_ultrafast_2022}.

The final result presented in this work directly compares the difference in the optical density due to a normalized computed result, thus, the subsequent change in optical density will be dominated by the overlap between the electron and hole envelope wavefunctions. The presence of inhomogenous and homogenous spectral broadening of NPl structures can be accounted for using a Lorentzian line-shape function as follows \cite{yu_optical_2020},
\begin{equation}\label{Eq.NPlBroadening}
	s(\nu) \sim \frac{1}{\pi}\frac{\gamma}{\big(h\nu - E_{Exc}\big)^2 + \gamma^2}
\end{equation}
calculated for a given exciton transition $E_{Exc}$ over the spectral range $\nu$. The broadening factor $\gamma$ is taken to be 20 meV consistent with the experimentally measured emission spectrum for NPls of 4.5 monolayers (ML) and 5.5 ML thicknesses \cite{yeltik_experimental_2015}.

\section{Electric field response of nanoplatelets}\label{sec.fieldresponse}

\begin{figure}
     \centering
     \begin{subfigure}[b]{0.45\textwidth}
         \centering
         \includegraphics[width=\textwidth]{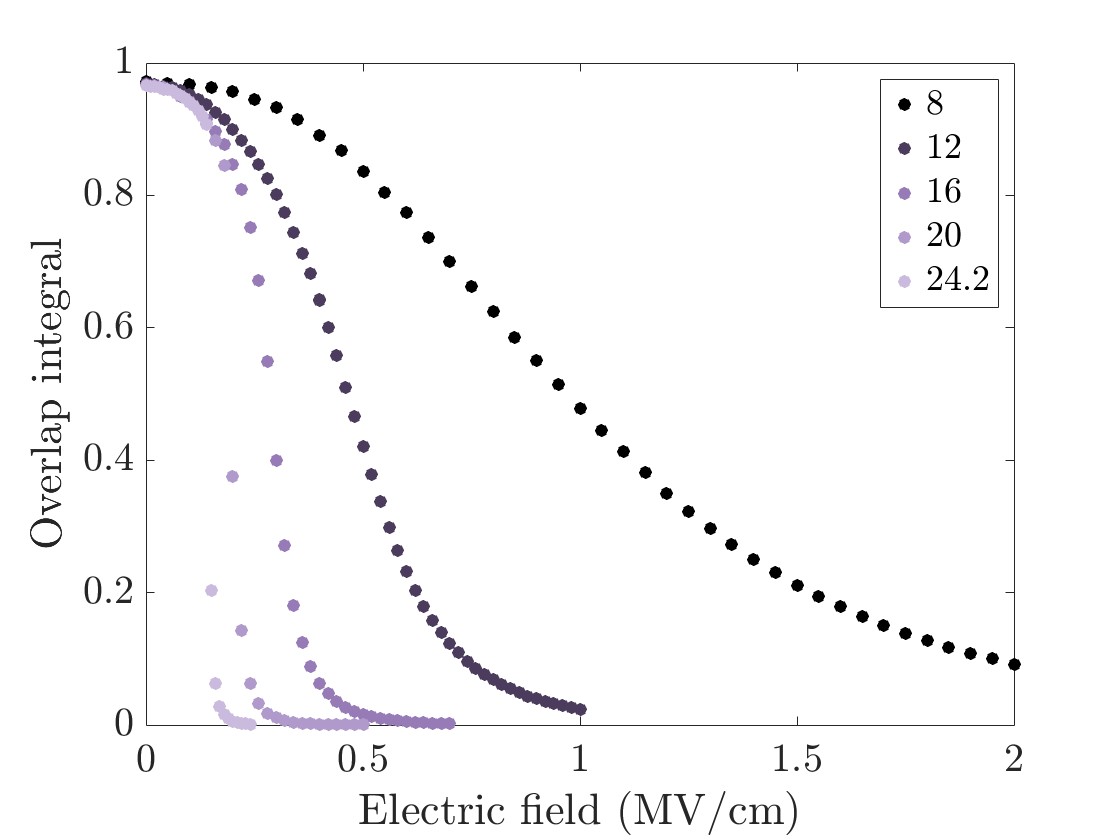}
         \caption{}\label{fig:overlap}
     \end{subfigure}
     \begin{subfigure}[b]{0.45\textwidth}
         \centering
         \includegraphics[width=\textwidth]{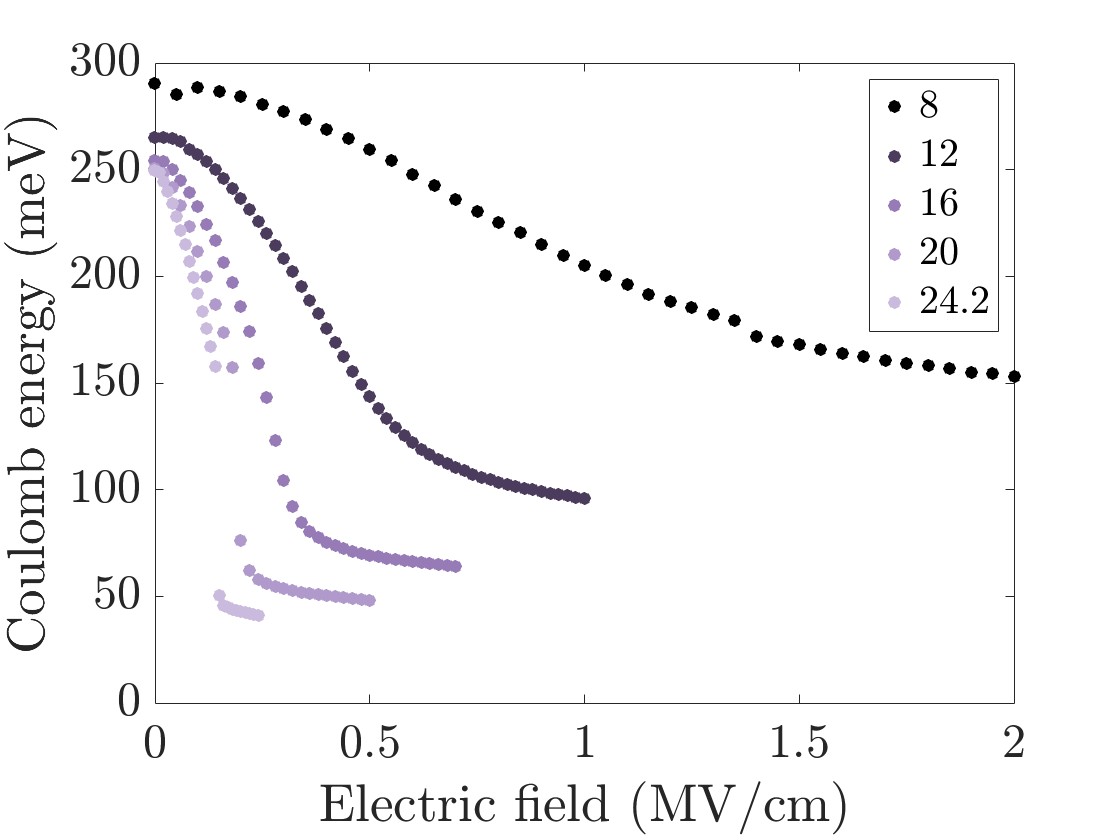}
         \caption{}\label{fig:Coulomb}
     \end{subfigure}
     \begin{subfigure}[b]{0.45\textwidth}
         \centering
         \includegraphics[width=\textwidth]{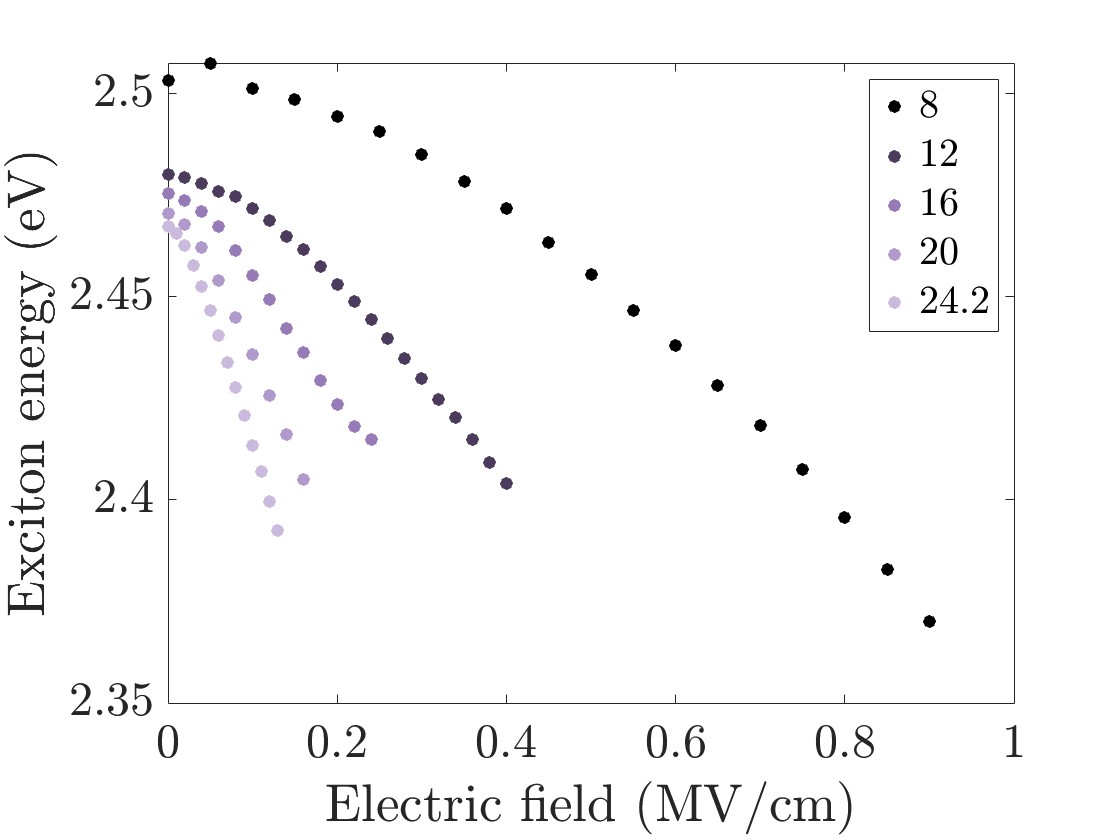}
         \caption{}\label{fig:shift}
     \end{subfigure}
        \caption{Calculated (a) overlap integral ($\big|\bra{\psi_f} \ket{\psi_i}\big|^2$), (b) Coulomb energy and (c) exciton transition energy for various CdSe nanoplatelets as a function of the applied electric field strength. The NPl dimensions consist of a constant thickness of 4.5 ML (1.35 nm), width of 8nm, and variable length of 8 nm, 12 nm, 16 nm, 20 nm and 24.2 nm.}
        \label{fig:overlapNshift}
\end{figure}

To study the field-induced electro-absorption properties of nanoplatelet structures, we consider an external electric field parallel to the largest lateral dimension.
In this study, we simulate a range of CdSe NPl dimensions, each with a fixed thickness of 4.5 ML (1.35 nm), width of 8 nm, and variable lengths of 8, 12, 16, 20 and 24.2 nm.
The absorption spectrum of CdSe NPls is dominated by the lowest-energy heavy-hole exciton transition, thus, this work considers the exciton transition between the ground state electron and ground state hole.
Fig.~\ref{fig:overlapNshift} displays the calculated overlap integral, Coulomb energy and exciton energy, all as a function of electric field strength for each of the NPl sample dimensions.

In Fig.~\ref{fig:overlap} the shortest NPl with a length of 8 nm exhibits a slow decline in the calculated overlap integral for increasing electric field strength.
As this dimension is comparable to the exciton Bohr radius for CdSe, this length-scale exhibits field-induced modulation consistent with quantum dot structures. 
As such, the spatial extent of the electron and hole wavefunctions are confined within the same vicinity, requiring significant electric field strengths to facilitate exciton dissociation. 
Upon increasing the lateral size of the NPl, we observe a more rapid decrease in the calculated overlap integral for comparatively lower electric field strengths.
This effect is consistent with the QCSE, a field-induced absorption modification, with the greatest change observed for the largest NPl dimension of 24.2 nm.
Given the larger lateral dimensions, the electron and hole wavefunctions are capable of delocalising more easily. 
Thus, upon the application of a small external electric field, the electron and hole are readily forced to opposite ends of the potential well and their overlap is greatly reduced.
Even larger NPl dimensions are expected to permit greater electron-hole dissociation at lower electric fields. 

While the Coulomb potential and overlap integral are calculated quite differently, both are heavily dependent on the individual electron and hole wavefunctions. 
For this reason, the corresponding Coulomb energies calculated in Fig.~\ref{fig:Coulomb} exhibit an asymptotic nature similar to the computed overlap integral for increasing electric field strengths. 
While the perturbing field causes the electron and hole to localise at opposite ends of the structure, their attractive Coulomb force is weakened. 
Accordingly, a combination of large lateral dimensions and an increasing perturbing field causes greater dissociation between the electron and hole wavefunctions, reducing their attractive Coulomb force. 
An interesting result in Fig.~\ref{fig:Coulomb} is that the Coulomb energies for the larger NPl structures are reduced by almost 200 meV with the increasing field. 
However, this is not the case for the shortest NPl of 8nm. 
Due to the strong confinement of the 8 nm NPl, the electron and hole wavefunctions remain in close proximity to one another, even at large electric fields. Therefore, their attractive Coulomb force remains high.

Since the Coulomb energies in Fig.~\ref{fig:Coulomb} are reduced by such a significant amount, the corresponding exciton transition energies show no real trend at large electric fields. 
This is a result of the electron and hole completely dissociating from one another due to the stronger electric field. 
For this reason,  Fig.\ref{fig:shift} displays the calculated exciton transition energy before their field-induced dissociation limit (defined in Appendix~\ref{Ap.limit}). 
The NPls dimension in Fig.~\ref{fig:shift} exhibit a strong field-induced red shift of approximately 60 to 130 meV. 
Again, we observe the largest field-induced changes for the longest NPl of 24.2 nm, particularly at relatively small electric field strengths. 
These results are consistent with the QCSE, and demonstrates greater electro-absorption changes for nanostructures with larger lateral dimensions.

\subsection{Change in optical density}\label{sec.deltaOD}

\begin{figure}
    \centering
    \includegraphics[width=0.45\textwidth]{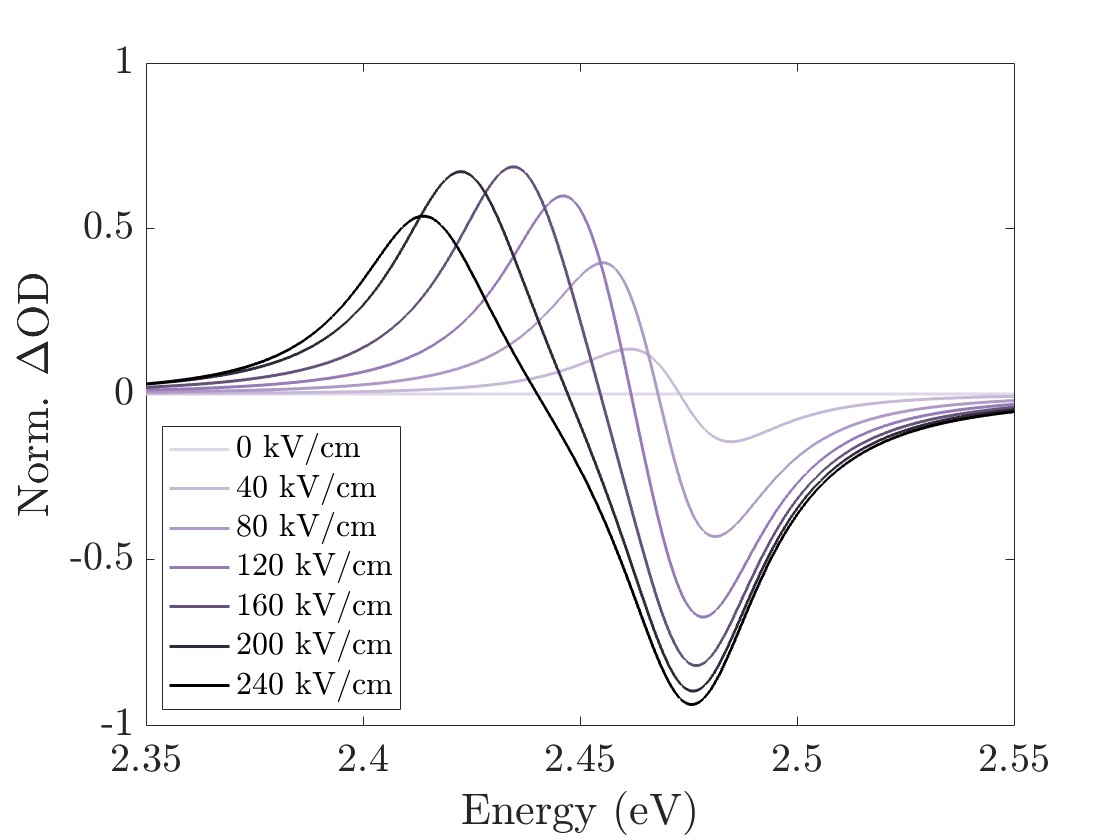}
    \caption{Normalised change in the simulated optical density for the lowest-energy exciton transition in a 16 nm CdSe NPl for a range of electric field strengths.}
    \label{fig:OptDensity}
\end{figure}

A common approach to characterise the electro-absorption in semiconductor nanostructures is to consider the change in optical density due to the applied field relative to the unperturbed case. 
Using Eq.~\ref{Eq.OpticalDensity}, we simulated the normalised difference in optical density for a variety of electric field strengths applied along the NPl's longest dimension. 
In Fig.~\ref{fig:OptDensity}, we consider a range of perturbing field strengths from 0 to 240 kV/cm, applied along the NPl length of 16 nm. 
All optical density calculations are normalised with respect to the unperturbed transition.

For each of the field strengths considered in Fig.~\ref{fig:OptDensity}, the negative change in the optical density centred at 2.475 eV indicates the original transition energy at zero field. 
Consistent with the QCSE, the introduction of an electric field causes a red shift in this transition indicated by the positive change in optical density centred at lower energies. 
This is accompanied by a reduced interband transition probability governed by the overlap integral. 
Generally, the magnitude of the QCSE increases with the width of the quantum well, with an upper limit given by the exciton Bohr radius. 
Although the length of the NPl significantly surpasses this upper limit, the enhanced exciton binding energies due to the dielectric mismatch counteract the field-induced exciton dissociation.
As a result, a greater field-induced spectral shift can be achieved before the electron-hole pair field-ionises.
Thus, the larger lateral dimensions of NPl geometries enable greater changes in the electro-absorption spectrum at significantly smaller electric fields compared to spherical quantum dots, which are in good agreement with experimental findings, such as those presented by Achtstein et al. \cite{achtstein_electroabsorption_2014}. 

It is interesting to note, however, that the spectral line-width of NPl's are less sensitive to such size variations \cite{yu_optical_2020,yeltik_experimental_2015}. 
This arises from the fact that the lateral dimension of NPls are usually much larger than its exciton Bohr radius. 
Therefore, the exciton transition energy for such NPls are influenced by their confining monolayer, and essentially unaffected by their length and width. 
This effect is highlighted in Fig.~\ref{fig:shift} at zero electric field. 
As the 8 nm NPl is comparable to the exciton Bohr radius, we observe an exciton energy much higher compared to that of the other NPl dimensions. 
Whereas, each of the NPls with lateral dimensions greater than their exciton Bohr radius only vary by about 12 meV. 
For this reason, NPl structures exhibit uniquely narrow spectral lines which are independent of inhomogeneous size distributions, with spectral FWHM typically as small as 30 to 50 meV \cite{yu_optical_2020}. 

\subsection{Field orientation broadening}\label{sec.orientation}

As variations in the NPl sizes have been ruled out as the dominant mechanism for spectral broadening \cite{swift_controlling_2024}, the persistence of unexpected inhomogeneous line-widths remains ambiguous.
We now consider random NPl orientation in the applied field as a potentially dominant contribution to spectral broadening.
Throughout experimental studies, it is common for the nanostructures to be oriented randomly in space \cite{yu_optical_2020,guillemeney_curvature_2022}. 
When exposed to a constant electric field, these random orientations lead to field-induced broadening in the measured absorption. 
In the case of NPl structures, all three dimensions of the device have different length-scales, each influenced to varying degrees by the QCSE. 
When the external electric field is applied along the length of a given NPl, these effects will be much more pronounced than when the electric field is applied along the width of the NPl. 
Therefore, the resulting spectral FWHM would be dominated by the individual, randomly orientated NPl within the plane.
It is important to note that we do not consider the impact of an electric field perpendicular to the NPl plane, as the applied field necessary to induce even a subtle perturbation along the confining monolayer exceeds the scope of this work.

\begin{figure}
	\centering
	\begin{overpic}[width=0.5\textwidth]{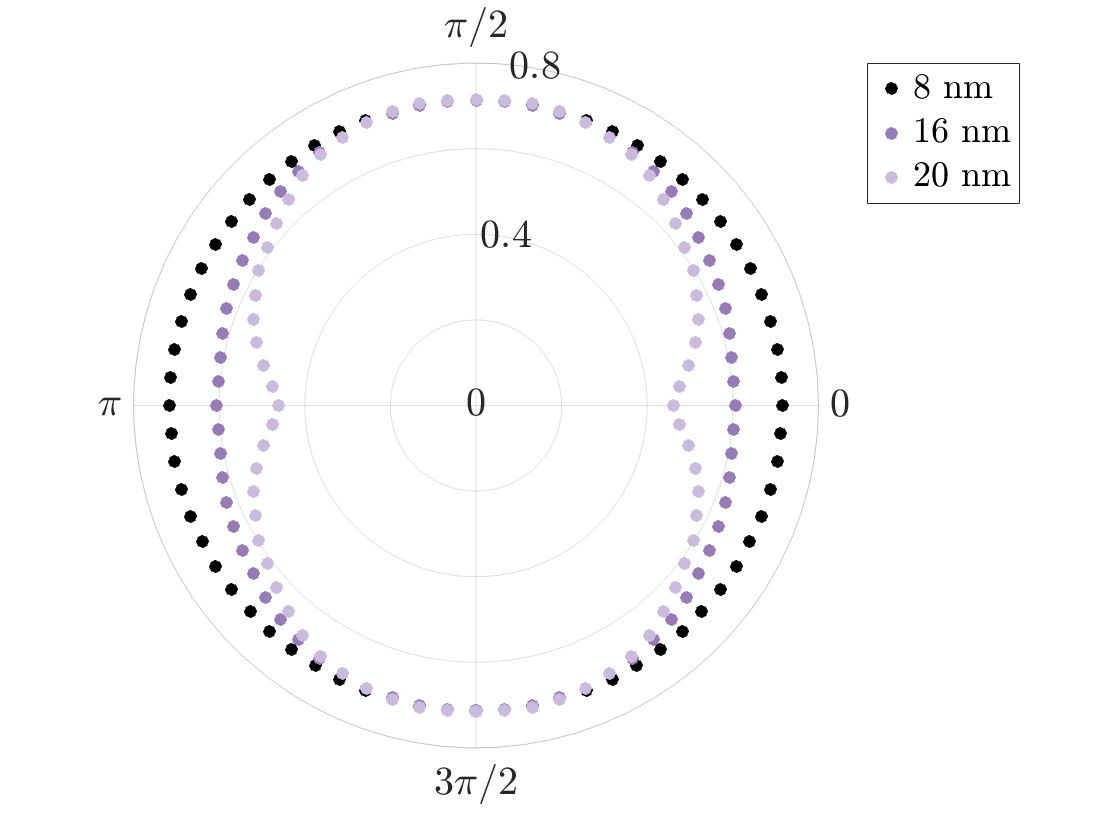}
		\put(75,5){\includegraphics[scale=0.1]{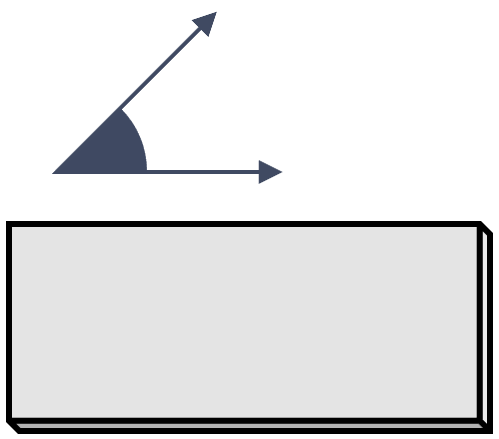}}
		\put(85,23){$\vec{E}$}
        \put(82,16.5){$\theta$}
	\end{overpic}
	\caption{Polar plot representing the field orientation-dependence of the transition matrix element, $\big|\bra{f}H_{int}\ket{i}\big|^2$ (see Eq.~\ref{Eq.MatrixElement}), for an applied electric field strength of 200 kV/cm. Angular axis corresponds to the angle ($\theta$) of the applied field in radians, while the radial concentric circles indicate the strength the computed matrix element. NPl dimensions include three different lengths of 8 nm, 16 nm, and 20 nm, all with a constant width of 8 nm and thickness of 4.5 ML (or 1.35 nm). The schematic to the bottom right depicts the alignment of the electric field relative to the NPl.}
	\label{fig:NPl_Polar}
\end{figure}

We highlight the influence of orientation in Fig.~\ref{fig:NPl_Polar}, by considering the transition matrix element for the ground state exciton as a function of the electric field orientation relative to the longest NPl dimension in the $xy$-plane. 
A simple diagram is included to the right depicting the alignment of the NPl geometry with a field oriented at 0 radians. 
The results in Fig.~\ref{fig:NPl_Polar} consider three NPls of different lengths, 8 nm, 16 nm, and 20 nm, all with the same width of 8nm and thickness of 4.5 ML (or 1.35 nm). 
Since the NPls are rectangular, to consider the possible orientations about the full $xy$-plane, we simply vary the electric field from 0 to $\pi/2$ radians and plot the results for a full $2\pi$ rotation. 
In this context, we apply the multi-step approach (See Appendix~\ref{Ap.multstep}) for each orientation rather than increasing field strength. 

As all three NPls in Fig.~\ref{fig:NPl_Polar} maintain the same width, their simulated transition strength is consistent with one another at field angles of $\pi/2$ and $3\pi/2$. 
Due to the square geometry of the 8 nm NPl, this amplitude is maintained for all orientations of the electric field in the $xy$-plane. 
For the larger NPls of 16 and 20 nm, however, this symmetry is removed and results in significantly reduced transition strength when at different orientations, with the greatest reduction occurring at angles of 0 and $\pi$, when the electric field is applied along the longest lateral dimension. 
A comparison between the 16 nm and 20 nm NPls reveals progressively larger changes in the probability amplitudes for different field angles for the larger device. 
For this reason, we expect to see greater spectral broadening for NPls with larger aspect ratios. 
An important result of the high symmetry observed in the NPl of length 8 nm is that we observe no change in the calculated matrix element. 
Therefore, the random orientation of square NPls in an electric field is not expected to induce any significant field-driven inhomogeneous broadening.

\subsection{Orientation-dependent absorption average}\label{sec.absorptionAVE}

\begin{figure}
	\centering
	\begin{subfigure}{0.41\textwidth}
    \centering
		\includegraphics[width=\textwidth]{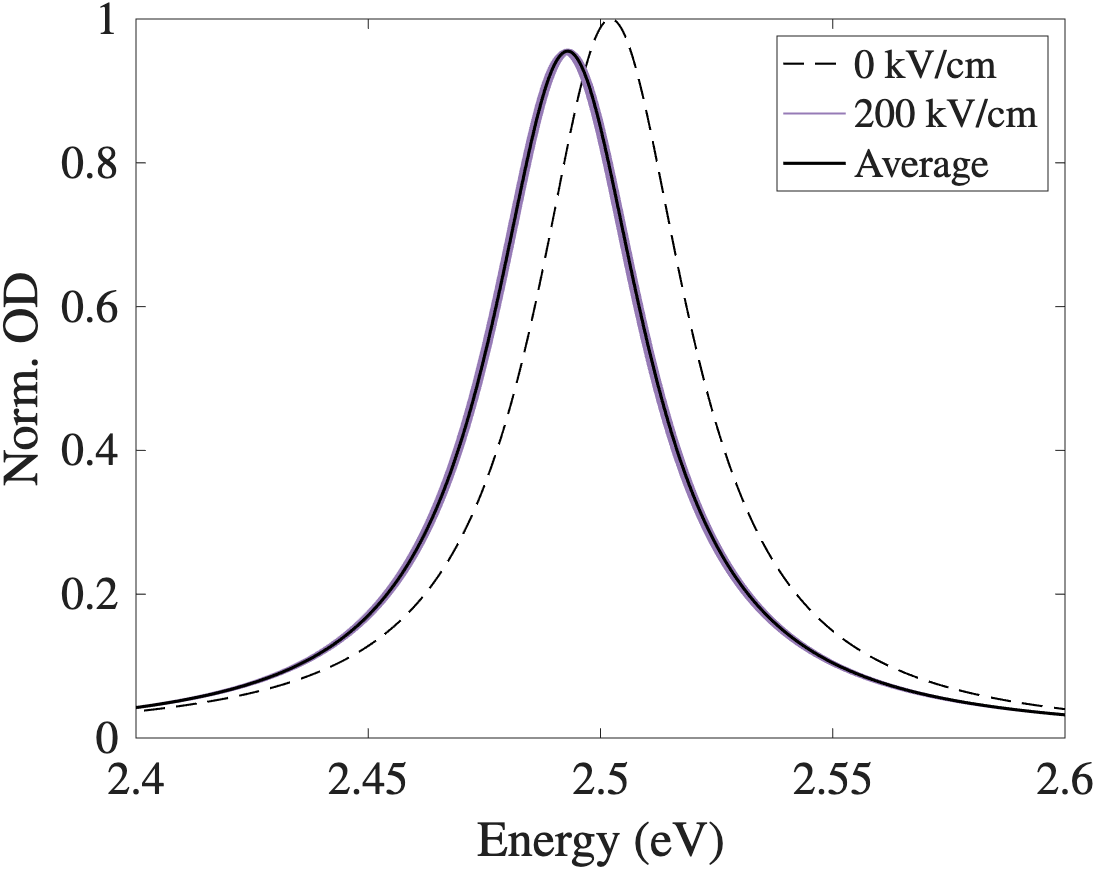}
		\caption{}\label{fig:NPl_FieldOrientation8}
	\end{subfigure}
	\begin{subfigure}{0.41\textwidth}
    \centering
		\includegraphics[width=\textwidth]{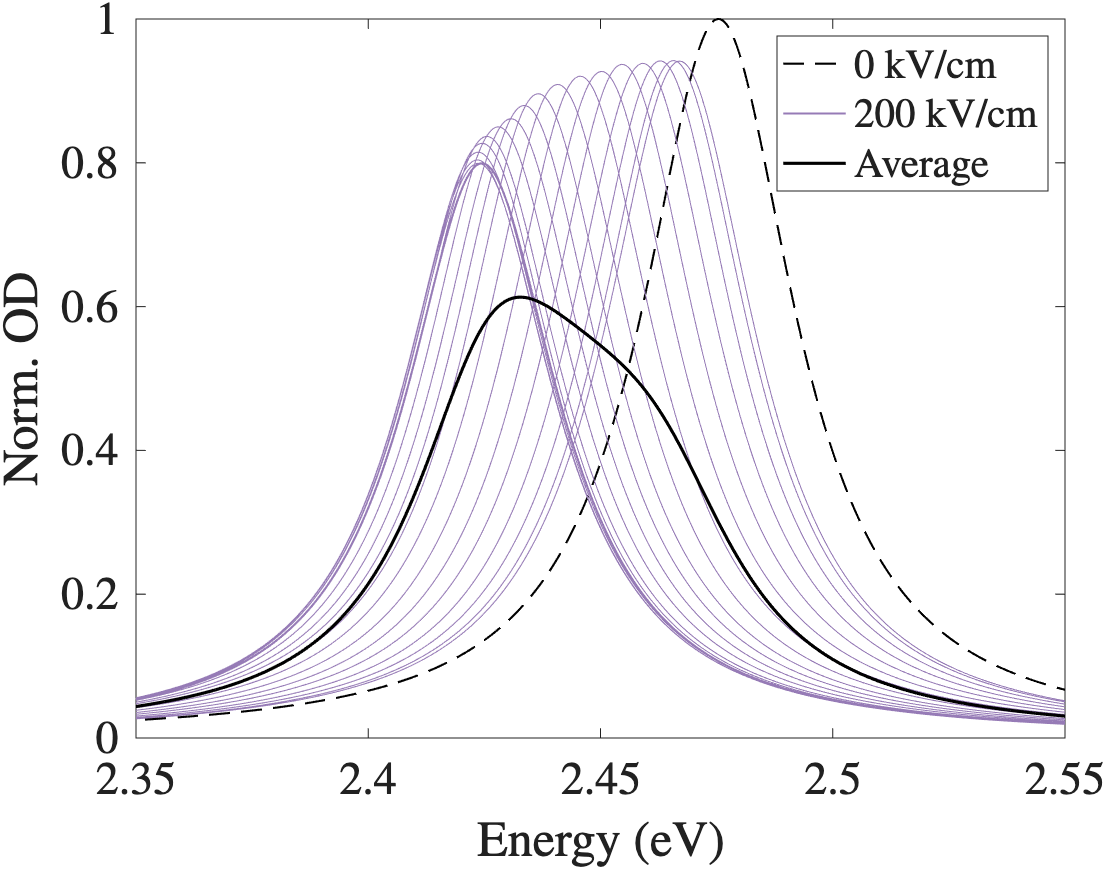}
		\caption{}\label{fig:NPl_FieldOrientation16}
	\end{subfigure}
	\caption[Electric field orientation-induced spectral broadening for a square and rectangular NPl geometry.]{Normalised optical density spectra for the lowest energy exciton transition at different electric field orientations in the $xy$-plane for (a) a square NPl geometry (8 nm x 8 nm x 4.5 ML), and (b) a rectangular NPl geometry (16 nm x 8 nm x 4.5 ML). The purple lines correspond to different orientation-dependent transitions considered in Fig.~\ref{fig:NPl_Polar} with an electric field strength of 200 kV/cm. The resultant spectrum with field-induced broadening is computed as the average of these orientation-dependent transitions, plotted as the solid black line. The unperturbed optical density is included for reference as the dashed black line.}
	\label{fig:NPl_FieldOrientation}
\end{figure}

To consider the field orientation-induced spectral broadening, we first calculating the optical density of the exciton transition corresponding to each field orientation considered in fig.~\ref{fig:NPl_Polar}. The minimum line-width of each isolated exciton transition is defined by the inhomogeneous broadening, which can be estimated using the Lorentzian in Eq.~\ref{Eq.NPlBroadening}. The simulated optical densities for the orientation-dependent exciton transitions are included in Fig.~\ref{fig:NPl_FieldOrientation8} for the NPl of length 8 nm, and in Fig.~\ref{fig:NPl_FieldOrientation16} for the NPl of length 16 nm. For comparison, the dashed black line shows the optical density for the same exciton transition without an external electric field. We then evaluate the inhomogeneous broadening due to the random distribution of NPl orientations with respect to the electric field by averaging these field-dependent spectra. The field-orientation average is included as the solid black line. Again, all optical density calculations are normalised with respect to the unperturbed transition.

Consistent with the QCSE, in the presence of a perturbing electric field the simulated exciton transition energies are red shifted for both NPl dimensions presented Fig.~\ref{fig:NPl_FieldOrientation}. As we have seen in Fig.~\ref{fig:NPl_Polar}, the square geometry of the 8 nm NPl results in effectively no variation in the calculated matrix element for different electric field orientations. This is reflected in Fig.~\ref{fig:NPl_FieldOrientation8}, as the individual orientation-dependent optical densities are unchanged. To this end, the orientation-averaged line-width remains symmetrical and there is effectively no field-induced broadening for the square NPl geometry. 

In Fig.~\ref{fig:NPl_FieldOrientation16} we see a very different effect. 
Due to the large aspect ratio of the 16 nm NPl, we observe greater variation throughout the orientation-dependent optical densities. 
As we have seen in Fig.~\ref{fig:NPl_Polar}, the greatest reduction in the transition strength occurs when the electric field is oriented parallel to the longest dimension of the NPl. 
In Fig.~\ref{fig:NPl_FieldOrientation16}, this corresponds to the lowest simulated optical density which experiences a more pronounced red shift compared to the other field orientations. 
These differences originate from the size-dependent electron and hole separation, which minimises when the field is parallel to the width of the NPl and maximises when the field is parallel to its length. 
As a result, the orientation-averaged spectra experience significantly more broadening compared to the square NPl, and generate an asymmetrical line-shape.

It can be seen in Fig.~\ref{fig:NPl_FieldOrientation16} that the FWHM of the fundamental peak increases from 40 meV for the unperturbed case to 66 meV in the presence of an external field. Such a large broadening in NPl structures are consistent with the effects observed in experiments \cite{achtstein_electroabsorption_2014, scott_time-resolved_2016} and through theoretical simulation \cite{tepliakov_field-induced_2016}. The electric field dependence of the FWHM indicates the presence of strong inhomogeneous broadening due to the randomised alignment of the NPl orientations with respect to the external field. 

Given this result, it is evident that the existence of subtle size variations in the NPl lateral dimensions will also give rise to spectral broadening effects in the presence of an external field. Generally, the size distribution of NPls do not affect the inhomogeneous broadening for an unperturbed system. However, the results of Fig.~\ref{fig:NPl_FieldOrientation16} highlight that the lateral dimensions are especially sensitive to the perturbing field. Thus, even minor variations in the NPl size will be sensitive to the applied electric field, leading to further inhomogeneous broadening that is not considered here.

It is interesting to note that the orientation-averaged spectrum in Fig.~\ref{fig:NPl_FieldOrientation16} reveals a maximum optical density skewed towards the low-energy side. One might instead expect the averaged peak position to remain closer to the highest energy individual peak of Fig.~\ref{fig:NPl_FieldOrientation16}. Examining the individual orientation-dependent spectra shows that rotating the field in the vicinity of the longest dimension produces only small changes in the exciton transition energies. This clusters more spectral weight at those lower energies, shifting the maximum optical density of the averaged spectrum towards the low-energy side.

Experimental observation of mono-dispersed NPls exposed to electric fields revealed only minor spectral shift in the fundamental transition peak \cite{achtstein_electroabsorption_2014}. Although an increasing electric field strength drove greater spectral broadening, consistent with our results, they report a significantly smaller field-induced Stark shift. It is important to note that our work only considers a field rotation within the $xy$-plane relative to the NPl. As the NPl is only a few monolayers thick, significantly larger electric field strengths would be necessary to induce an energetic Stark shift for the field-dependent transition along this axis. Therefore, we neglect the effects of the electric field applied along the monolayer of the NPl and focus on the electro-absorption changes along the lateral dimensions of the NPl. However, if our orientation-averaged spectral broadening was to include the effects of fields perpendicular to the NPl plane, we would see this spectral line-width extend to the high-energy side of the spectrum, consistent with the experimental results. Such field-induced changes along all three dimensions can be observed qualitatively in the theoretical calculation presented by Tepliakov et al. \cite{tepliakov_field-induced_2016}, albeit, without including the self-consistent Schrödinger-Poisson solution.

\section{Conclusion}\label{sec.conclusion}

In conclusion, we simulated the optical response of NPl structures exposed to an external electric field. 
Within our computational scheme, we successfully included proper treatment of the attractive Coulomb potential between electron-hole pairs and the influence of the surrounding ligand dielectric environment. 
Both of these features significantly impacting the exciton transition energy and exciton binding energy. 
We demonstrated that the large lateral dimensions and strong one-dimensional confinement of NPl structures offer significantly enhanced electro-absorption changes compared to quantum dots. 
The fact that such field-induced modifications can be accessed at substantially lower electric fields supports the use of NPl geometries as effective electro-optic devices. 
We also demonstrated that the strength of the QCSE is heavily influenced by the nanocrystal orientation relative to the applied field and their lateral size. 
As such, we suggest that NPls of larger lateral dimensions would be capable of accessing greater absorption changes at significantly reduced electric field strengths. 
Moreover, we showed that field-induced spectral broadening is greatly enhanced in ensembles of nanoplatelets where all three length-scales differ, but absent in the electro-absorption of those with uniform dimensionality. 
Each of these properties highlight the ability to flexibly engineer field-induced absorption changes useful for functional device design.

\newpage
\section{Appendices}\label{sec.App}

\subsection{Numerical convergence}\label{Ap.multstep}

In section~\ref{sec.FEM} we include a linear multi-step method within our self-consistent schema, the details of that are discussed here. During numerical convergence, we identified a small limitation of the self-consistent iterative scheme specific to NPl geometries, uncommon in nanostructures with smaller and equally proportioned dimensionality such as quantum dot spheres. This limitation arises due to the competing influence of the electric field and the attractive Coulomb force between electron-hole pairs.
During the first iteration of the self-consistent Schrödinger-Poisson equation the attractive Coulomb potential between the electron-hole pair is neglected. By applying an external electric field, the electron and hole are forced to opposite ends of the structure. During the subsequent iterations the effective Coulomb potential is included, forcing each of the carriers into close proximity until suitable convergence is met. In the case of NPls, the large lateral dimensions gives rise to an oscillatory ``swapping'' behaviour. When subject to a low electric field, the electron and hole are capable of separating over a large distance with negligable overlap. Given the dielectric enhanced Coulomb potential the electron and hole swap sides. Despite the self-consistent efforts to find convergence, each successive iteration causes the electron and hole to constantly swap sides. This prohibits successful numerical convergence and reduces numerical efficiency.

We employ a linear multi-step method within our self-consistent schema to effectively reduce the oscillatory ``swapping'' behaviour and accelerate convergence without disrupting numerical accuracy. This method effectively sweeps the electric field in small increments between each Schrödinger-Poisson loop, and use the previously converged Coulomb potential as the initial iteration’s Coulomb term for the next field step.
In this work, each simulated NPl is fixed with a thickness of 4.5 MLs (1.35 nm) and a width of 8 nm. Menawhile, we consider NPls of various lengths and find that increments of 20kV/cm are appropriate for lengths of 12 nm, 16 nm and 20 nm, while smaller increments of 10 kV/cm are more effective for the 24.2 nm NPls. We also conduct simulations for a NPl length of 8nm, which is comparable to the exciton Bohr radius and does not require the multi-step approach in order to achieve convergence.

\subsection{Random sampling}\label{Ap.randomSampling}

This section presents the random sampling approach used to collect an unbiased set of discrete points to represent the charge distribution throughout the nanoplatelet structure. 
This approach is useful when calculating the boundary conditions for the Coulomb potential as discussed in section~\ref{sec.boundary}.

Given a sphere of radius $R$ centred at the origin (0,0,0), the location for a sample point is defined by its radius within the sphere, $r \in [0,R]$, its azimuthal angle around the horizontal axis, $\theta \in [0, 2\pi]$, and polar angle, $\phi \in [0, \pi]$. 
One could attempt to generate a uniform distribution of points within the spherical domain by collecting a uniform distribution of values for $r$, $\theta$, and $\phi$. 
However, after mapping the set of points into Cartesian coordinates, we do not observe the uniform distribution we expect. 
Instead, we observe a clustering of points throughout. 
This result is twofold. 
The first arises from the radius of the sample points, $r$, localising at the centre of the sphere. 
The second is due to a restriction of points at the polls defined by the polar angle, $\phi$. 
Both of these observations can be explained through probability theory as follows.

The probability density function (PDF) for a uniform one-dimensional distribution between two values, $a$ and $b$, is described as
\begin{equation}
	f(x) = \frac{1}{b-a}.
\end{equation} 
this equation demonstrates that all values between the bounds have the same probability of being randomly chosen. 
However, when we consider an infinitesimal volume of a sphere 
\begin{equation}\label{Eq:finiteVol}
	dV = r^2 \sin(\phi) d\phi d\theta dr
\end{equation}
we see that this volume is in fact dependent on both $r^2$ and $\sin(\phi)$. 
As a consequence, the PDF of random sampling within the sphere will not be a constant as expected, but will be directly proportional with these factors.

Our first task in this section is to acquire a uniform distribution in regards to the radius. 
A relatively simple way to visualise this phenomenon is by considering two shells within our sphere with different radii, $r_1\in [0, 0.1R]$ and $r_2\in [0.9R, R]$. 
Evidently, the surface area for $r_1$ is much smaller than the surface area of $r_2$. 
However, both shells are just as likely to be chosen out of a uniform sample. 
This then results in a larger density of samples at $r_1$ compared to $r_2$. 
In order to rectify this, we can skew the uniform distribution to favour larger radii using the statistical theory approach known as inverse transform sampling, where an arbitrary continuous random variable is converted into a uniform random variable. A full analytical derivation of this approach can be found throughout numerous texts \cite{kroese_statistical_2014}, thus, won't be demonstrated here.

To achieve a uniform density throughout the entire sphere we make use of the uniform distribution $U[0,1]$, where we collect a random variable, $u$, which is then used to compute $r$, 
\begin{equation}
	r = R\sqrt[3]{u}
\end{equation}

As mentioned at the start of this section, this problem is twofold as an infinitesimal volume inside the sphere is also dependent on $\sin(\phi)$ in Eq.~\ref{Eq:finiteVol}. 
This dependency results in a large density of samples generated at the equators of our sphere. 
To remove this and generate an evenly distributed random sample set throughout the spherical geometry we set $\phi$ as follows,
\begin{equation}
	\phi = \arccos(1-2u) 
\end{equation}
making use of a random variable, $u$, from the uniform distribution, $U[0,1]$.

When modelling nanoplatelets, the enclosing volume is an ellipsoid, therefore, the necessary Cartesian coordinates can be obtained using the following conversions,
\begin{equation} \label{Eq: cartesianCoords}
	\begin{split}
		x & = a r \sin(\phi) \cos(\theta)\\
		y & = b r \sin(\phi) \sin(\theta)\\
		z & = c r \cos(\phi)
	\end{split}
\end{equation}

\subsection{Dissociation limit}\label{Ap.limit}

We define the field-induced dissociation limit as the point in which the electric field alters the individual electron and hole energies more than the Coulomb force. 
Thus, in section~\ref{sec.fieldresponse}, we only consider electric field strengths that satisfy the following condition,
\begin{equation}
	\Delta E_e(F) + \Delta E_h(F) < E_{\mathrm{Col}}(F).
\end{equation}
where, $\Delta E_e(F) = E_e(F) - E_e(0)$ considers the change in the electron's non-interacting energy due to the electric field, $\Delta E_h(F) = E_h(F) - E_h(0)$ is that for the non-interacting hole, and $E_{\mathrm{Col}}(F)$ is the interacting Coulomb energy for that same electric field.

\section*{Acknowledgements}

The authors gratefully acknowledge the Australian Research Council (grant number CE170100026) for funding and the National Computational Infrastructure (NCI), supported by the Australian Government, for the computational resources.

\bibliography{THzNPlRefs.bib}

@article{achtstein_electroabsorption_2014,
	title = {Electroabsorption by {0D}, {1D}, and {2D} {Nanocrystals}: {A} {Comparative} {Study} of {CdSe} {Colloidal} {Quantum} {Dots}, {Nanorods}, and {Nanoplatelets}},
	volume = {8},
	issn = {1936086X},
	doi = {10.1021/NN503745U/ASSET/IMAGES/LARGE/NN-2014-03745U_0005.JPEG},
	number = {8},
	journal = {ACS Nano},
	publisher = {American Chemical Society},
	author = {Achtstein, Alexander W. and Prudnikau, Anatol V. and Ermolenko, Maxim V. and Gurinovich, Leonid I. and Gaponenko, Sergey V. and Woggon, Ulrike and Baranov, Alexander V. and Leonov, Mikhail Yu and Rukhlenko, Ivan D. and Fedorov, Anatoly V. and Artemyev, Mikhail V.},
	month = aug,
	year = {2014},
	pages = {7678--7686},
}

@article{benchamekh_tight-binding_2014,
	title = {Tight-{Binding} {Calculations} of {Image}-{Charge} {Effects} in {Colloidal} {Nanoscale} {Platelets} of {CdSe}},
	volume = {89},
	issn = {1098-0121},
	doi = {10.1103/PhysRevB.89.035307},
	number = {3},
	journal = {Physical Review B},
	author = {Benchamekh, R. and Gippius, N. A. and Even, J. and Nestoklon, M. O. and Jancu, J.-M. and Ithurria, S. and Dubertret, B. and Efros, {\textbackslash}relax Al. L. and Voisin, P.},
	month = jan,
	year = {2014},
	pages = {035307},
}

@article{bockelmann_interband_1992,
	title = {Interband {Absorption} in {Quantum} {Wires}. {I}. {Zero}-magnetic-field {Case}},
	volume = {45},
	copyright = {http://link.aps.org/licenses/aps-default-license},
	issn = {0163-1829, 1095-3795},
	doi = {10.1103/PhysRevB.45.1688},
	number = {4},
	urldate = {2025-06-20},
	journal = {Physical Review B},
	author = {Bockelmann, U. and Bastard, G.},
	month = jan,
	year = {1992},
	pages = {1688--1699},
}

@article{bouet_flat_2013,
	title = {Flat {Colloidal} {Semiconductor} {Nanoplatelets}},
	volume = {25},
	issn = {08974756},
	doi = {10.1021/CM303786A/ASSET/IMAGES/LARGE/CM-2012-03786A_0008.JPEG},
	number = {8},
	journal = {Chemistry of Materials},
	publisher = {American Chemical Society},
	author = {Bouet, Cécile and Tessier, Mickael D. and Ithurria, Sandrine and Mahler, Benoit and Nadal, Brice and Dubertret, Benoit},
	month = apr,
	year = {2013},
	pages = {1262--1271},
}

@article{gollner_ultrafast_2022,
	title = {Ultrafast {Electro}-{Absorption} {Switching} in {Colloidal} {CdSe}/{CdS} {Core}/{Shell} {Quantum} {Dots} {Driven} by {Intense} {THz} {Pulses}},
	volume = {10},
	issn = {2195-1071},
	doi = {10.1002/adom.202102407},
	number = {9},
	urldate = {2025-06-05},
	journal = {Advanced Optical Materials},
	publisher = {John Wiley \& Sons, Ltd},
	author = {Gollner, Claudia and Jutas, Rokas and Kreil, Dominik and Dirin, Dmitry N. and Boehme, Simon C. and Baltuška, Andrius and Kovalenko, Maksym V. and Pugžlys, Audrius},
	month = may,
	year = {2022},
	pages = {2102407},
}

@article{guillemeney_curvature_2022,
	title = {Curvature and {Self}-{Assembly} of {Semi}-{Conducting} {Nanoplatelets}},
	volume = {5},
	issn = {2399-3669},
	doi = {10.1038/s42004-021-00621-z},
	number = {1},
	journal = {Communications Chemistry 2022 5:1},
	publisher = {Nature Publishing Group},
	author = {Guillemeney, Lilian and Lermusiaux, Laurent and Landaburu, Guillaume and Wagnon, Benoit and Abécassis, Benjamin},
	month = jan,
	year = {2022},
	pages = {1--11},
}

@article{ithurria_colloidal_2011,
	title = {Colloidal {Nanoplatelets} with {Two}-{Dimensional} {Electronic} {Structure}},
	volume = {10},
	issn = {1476-4660},
	doi = {10.1038/nmat3145},
	number = {12},
	journal = {Nature Materials 2011 10:12},
	publisher = {Nature Publishing Group},
	author = {Ithurria, S. and Tessier, M. D. and Mahler, B. and Lobo, R. P.S.M. and Dubertret, B. and Efros, Al L.},
	month = oct,
	year = {2011},
	pages = {936--941},
}

@book{Wohlfarth1996,
   author = {Ch Wohlfarth and Wohlfarth B},
   city = {Berlin/Heidelberg},
   doi = {10.1007/b85533},
   editor = {M. D. Lechner},
   isbn = {3-540-60596-7},
   publisher = {Springer-Verlag},
   title = {Refractive Indices of Organic Liquids},
   volume = {38B},
   year = {1996}
}

@article{klimov_single-exciton_2007,
	title = {Single-{Exciton} {Optical} {Gain} in {Semiconductor} {Nanocrystals}},
	volume = {447},
	issn = {1476-4687},
	doi = {10.1038/nature05839},
	number = {7143},
	journal = {Nature},
	author = {Klimov, Victor I. and Ivanov, Sergei A. and Nanda, Jagjit and Achermann, Marc and Bezel, Ilya and McGuire, John A. and Piryatinski, Andrei},
	month = may,
	year = {2007},
	pages = {441--446},
}

@article{li_uniform_2012,
	title = {Uniform {Thickness} and {Colloidal}-{Stable} {CdS} {Quantum} {Disks} with {Tunable} {Thickness}: {Synthesis} and {Properties}},
	volume = {5},
	issn = {19980000},
	doi = {10.1007/s12274-012-0214-5},
	number = {5},
	journal = {Nano Research},
	publisher = {Tsinghua University Press},
	author = {Li, Zheng and Qin, Haiyan and Guzun, Dorel and Benamara, Mourad and Salamo, Gregory and Peng, Xiaogang},
	year = {2012},
	pages = {337--351},
}

@article{lorenzon_reversed_2015,
	title = {Reversed {Oxygen} {Sensing} {Using} {Colloidal} {Quantum} {Wells} towards {Highly} {Emissive} {Photoresponsive} {Varnishes}},
	volume = {6},
	issn = {2041-1723},
	doi = {10.1038/ncomms7434},
	number = {1},
	journal = {Nature Communications 2015 6:1},
	publisher = {Nature Publishing Group},
	author = {Lorenzon, Monica and Christodoulou, Sotirios and Vaccaro, Gianfranco and Pedrini, Jacopo and Meinardi, Francesco and Moreels, Iwan and Brovelli, Sergio},
	month = mar,
	year = {2015},
	pages = {1--9},
}

@article{miller_band-edge_1984,
	title = {Band-{Edge} {Electroabsorption} in {Quantum} {Well} {Structures}: {The} {Quantum}-{Confined} {Stark} {Effect}},
	volume = {53},
	issn = {00319007},
	doi = {10.1103/PhysRevLett.53.2173},
	number = {22},
	journal = {Physical Review Letters},
	author = {Miller, D. A.B. and Chemla, D. S. and Damen, T. C. and Gossard, A. C. and Wiegmann, W. and Wood, T. H. and Burrus, C. A.},
	year = {1984},
	pages = {2173--2176},
}

@article{pelton_carrier_2018,
	title = {Carrier {Dynamics}, {Optical} {Gain}, and {Lasing} with {Colloidal} {Quantum} {Wells}},
	volume = {122},
	issn = {19327455},
	doi = {10.1021/ACS.JPCC.7B12629/ASSET/IMAGES/LARGE/JP-2017-126292_0001.JPEG},
	number = {20},
	journal = {Journal of Physical Chemistry C},
	publisher = {American Chemical Society},
	author = {Pelton, Matthew},
	month = may,
	year = {2018},
	pages = {10659--10674},
}

@article{sahin_self-consistent_2009,
	title = {Self-{Consistent} {Computation} of {Electronic} and {Optical} {Properties} of a {Single} {Exciton} in a {Spherical} {Quantum} {Dot} via {Matrix} {Diagonalization} {Method}},
	volume = {106},
	issn = {0021-8979, 1089-7550},
	doi = {10.1063/1.3197034},
	number = {4},
	urldate = {2025-06-20},
	journal = {Journal of Applied Physics},
	author = {Şahin, Mehmet and Nizamoglu, Sedat and Kavruk, A. Emre and Demir, Hilmi Volkan},
	month = aug,
	year = {2009},
	pages = {043704},
}

@article{scott_time-resolved_2016,
	title = {Time-{Resolved} {Stark} {Spectroscopy} in {CdSe} {Nanoplatelets}: {Exciton} {Binding} {Energy}, {Polarizability}, and {Field}-{Dependent} {Radiative} {Rates}},
	volume = {16},
	issn = {15306992},
	doi = {10.1021/ACS.NANOLETT.6B03244/ASSET/IMAGES/LARGE/NL-2016-03244K_0006.JPEG},
	number = {10},
	journal = {Nano Letters},
	publisher = {American Chemical Society},
	author = {Scott, Riccardo and Achtstein, Alexander W. and Prudnikau, Anatol V. and Antanovich, Artsiom and Siebbeles, Laurens D.A. and Artemyev, Mikhail and Woggon, Ulrike},
	month = oct,
	year = {2016},
	pages = {6576--6583},
}

@article{shornikova_exciton_2021,
	title = {Exciton {Binding} {Energy} in {CdSe} {Nanoplatelets} {Measured} by {One}- and {Two}-{Photon} {Absorption}},
	volume = {21},
	issn = {1530-6984},
	doi = {10.1021/acs.nanolett.1c04159},
	number = {24},
	journal = {Nano Letters},
	publisher = {American Chemical Society},
	author = {Shornikova, Elena V. and Yakovlev, Dmitri R. and Gippius, Nikolay A. and Qiang, Gang and Dubertret, Benoit and Khan, Ali Hossain and Giacomo, Alessio Di and Moreels, Iwan and Bayer, Manfred},
	month = dec,
	year = {2021},
	pages = {10525--10531},
}

@article{sigle_ultrathin_2015,
	title = {Ultrathin {CdSe} in {Plasmonic} {Nanogaps} for {Enhanced} {Photocatalytic} {Water} {Splitting}},
	volume = {6},
	issn = {19487185},
	doi = {10.1021/ACS.JPCLETT.5B00279/SUPPL_FILE/JZ5B00279_SI_001.PDF},
	number = {7},
	journal = {Journal of Physical Chemistry Letters},
	publisher = {American Chemical Society},
	author = {Sigle, Daniel O. and Zhang, Liwu and Ithurria, Sandrine and Dubertret, Benoit and Baumberg, Jeremy J.},
	month = apr,
	year = {2015},
	pages = {1099--1103},
}

@article{swift_controlling_2024,
	title = {Controlling {Light} {Emission} from {Semiconductor} {Nanoplatelets} {Using} {Surface} {Chemistry}},
	volume = {15},
	issn = {2041-1723},
	doi = {10.1038/s41467-024-51842-4},
	number = {1},
	urldate = {2025-12-11},
	journal = {Nature Communications},
	author = {Swift, Michael W. and Efros, Alexander L. and Erwin, Steven C.},
	month = sep,
	year = {2024},
	pages = {7737},
}

@article{tepliakov_quantum_2016,
	title = {Quantum {Theory} of {Electroabsorption} in {Semiconductor} {Nanocrystals}},
	volume = {24},
	issn = {1094-4087},
	doi = {10.1364/OE.24.000A52},
	number = {2},
	journal = {Optics Express},
	publisher = {Optica Publishing Group},
	author = {Tepliakov, Nikita V. and Leonov, Mikhail Yu. and Baranov, Alexander V. and Fedorov, Anatoly V. and Rukhlenko, Ivan D.},
	month = jan,
	year = {2016},
	pages = {A52},
}

@article{tepliakov_field-induced_2016,
	title = {Field-{Induced} {Broadening} of {Electroabsorption} {Spectra} of {Semiconductor} {Nanorods} and {Nanoplatelets}},
	volume = {120},
	issn = {19327455},
	doi = {10.1021/acs.jpcc.5b08424},
	number = {4},
	journal = {Journal of Physical Chemistry C},
	publisher = {American Chemical Society},
	author = {Tepliakov, Nikita V. and Ponomareva, Irina O. and Leonov, Mikhail Yu and Baranov, Alexander V. and Fedorov, Anatoly V. and Rukhlenko, Ivan D.},
	month = feb,
	year = {2016},
	pages = {2379--2385},
}

@book{wohlfarth_refractive_1996,
	title = {Refractive {Indices} of {Organic} {Liquids}},
	volume = {38B},
	isbn = {3-540-60596-7},
	doi = {10.1007/b85533},
	publisher = {Springer-Verlag},
	author = {Wohlfarth, Ch and Wohlfarth, B.},
	editor = {Lechner, M. D.},
	year = {1996},
}

@article{yeltik_experimental_2015,
	title = {Experimental {Determination} of the {Absorption} {Cross}-{Section} and {Molar} {Extinction} {Coefficient} of {Colloidal} {CdSe} {Nanoplatelets}},
	volume = {119},
	issn = {1932-7447, 1932-7455},
	doi = {10.1021/acs.jpcc.5b09275},
	number = {47},
	urldate = {2025-12-11},
	journal = {The Journal of Physical Chemistry C},
	author = {Yeltik, Aydan and Delikanli, Savas and Olutas, Murat and Kelestemur, Yusuf and Guzelturk, Burak and Demir, Hilmi Volkan},
	month = nov,
	year = {2015},
	pages = {26768--26775},
}

@article{yu_optical_2020,
	title = {Optical {Properties} and {Applications} of {Two}-dimensional {CdSe} {Nanoplatelets}},
	volume = {2},
	issn = {2567-3165},
	doi = {10.1002/inf2.12106},
	number = {5},
	journal = {InfoMat},
	publisher = {Blackwell Publishing Ltd},
	author = {Yu, Jiahao and Chen, Rui},
	month = sep,
	year = {2020},
	pages = {905--927},
}

@article{Movilla2020,
   author = {José L. Movilla and Josep Planelles and Juan I. Climente},
   doi = {10.1021/acs.jpclett.0c00855},
   issn = {19487185},
   issue = {9},
   journal = {Journal of Physical Chemistry Letters},
   month = {5},
   note = {Theoretic results using COMSOL - Theoretical calculationsindicate that dielectric confinement in cofacial stacks cansignificantly alter emission spectra due to inter-NPL cou-pling},
   pages = {3294-3300},
   pmid = {32272016},
   publisher = {American Chemical Society},
   title = {Dielectric Confinement Enables Molecular Coupling in Stacked Colloidal Nanoplatelets},
   volume = {11},
   year = {2020}
}

@incollection{rapp_engineering_2017,
	title = {Engineering {Mathematics}},
	copyright = {https://www.elsevier.com/tdm/userlicense/1.0/},
	isbn = {978-1-4557-3141-1},
	doi = {10.1016/B978-1-4557-3141-1.50003-4},
	urldate = {2025-09-12},
	booktitle = {Microfluidics: {Modelling}, {Mechanics} and {Mathematics}},
	publisher = {Elsevier},
	author = {Rapp, Bastian E.},
	year = {2017},
	pages = {21--50},
}

@book{kroese_statistical_2014,
	address = {New York, NY},
	series = {{SpringerLink} {Bücher}},
	title = {Statistical {Modeling} and {Computation}},
	isbn = {978-1-4614-8775-3},
	doi = {10.1007/978-1-4614-8775-3},
	publisher = {Springer},
	author = {Kroese, Dirk P. and Chan, Joshua},
	year = {2014},
}

\end{document}